# Diagnosing Coordination Failures in Multi-Agent LLM Systems: Plan Visibility, Revision Timing, and Task-Specific Remedies

**Shun Cao**

School of Management, Binghamton University, State University of New York

PO Box 6000, Binghamton, NY 13902-6000, USA

ORCID: https://orcid.org/0000-0001-7014-0728

**Corresponding author:** Shun Cao, scao12@binghamton.edu

# Diagnosing Coordination Failures in Multi-Agent LLM Systems: Plan Visibility, Revision Timing, and Task-Specific Remedies

## Abstract

Shared digital infrastructures increasingly bring together AI agents acting for different principals, yet little is known about how information visibility and revision timing jointly shape their coordination. This work studies 1,817 organizations of 14 LLM agents (GPT-6 Luna and DeepSeek V4.1) performing threshold-provision, congestion, and renewable-commons tasks. Under simultaneous revision, full visibility reduced goal attainment below isolation by 41 percentage points for GPT-6 Luna and 15 for DeepSeek, whereas sequential revision raised attainment in congestion and the commons over 97%. The mechanisms differed across tasks. In congestion, agents did not sufficiently scale corrections to the number of concurrent revisers, producing aggregate overshoot; a team-total dashboard did not prevent it. In threshold provision, visible nonparticipation triggered further withdrawal for GPT-6 Luna, which the dashboard substantially reduced. These findings provide observable diagnostics for coordination failures and show that infrastructure design should match information and update policies to the mechanism generating failure.

# 1. Introduction

AI agents are beginning to act for organizations rather than only assist individual users. Retailers use AI systems to negotiate terms with suppliers (Sirtori & Case, 2023), more than 100 technology companies support an open protocol through which agents built by different vendors can discover one another and exchange information (Linux Foundation, 2025), and adopting organizations report deploying agents with bounded autonomy while regarding coordination among interconnected agents as an unresolved governance problem (OECD, 2026). Information systems (IS) research has begun to theorize agentic information systems (Holldack et al., 2026; Kumar et al., 2026), delegation to agentic IS artifacts (Baird & Maruping, 2021), and multi-agent AI in which the coordination of agents’ actions is a core component (Allmendinger et al., 2026). Much of this work concerns a single user or a single owner orchestrating cooperating AI agents. A different configuration is emerging as well: agents that act for different principals and interact only through shared infrastructure, such as a resource pool, a marketplace, or a scheduling system run by an operator.

When independently controlled agents meet on shared digital infrastructure, the platform operator may have limited control over their underlying models or objectives but can still shape the environment through which they interact. Among the available design choices, this study focuses on two. The first is information architecture: what the shared state discloses, such as individual plans, plans of selected neighbors, or only an aggregate. IS research treats such disclosure choices as part of a platform’s transparency strategy (Granados et al., 2010). The second is the update protocol: whether agents act on the shared state simultaneously, in batches, or sequentially. Multi-agent systems research treats orchestration and workflow sequencing as central elements of system design (Allmendinger et al., 2026). Both choices can be implemented at the shared-infrastructure layer without requiring changes to the agents’ underlying models.

Prior work shows that both update protocols and information representation can alter collective dynamics, but these effects have been established in different settings and through different mechanisms. Theoretical work shows that collective outcomes can depend on whether updating is discrete or continuous (Huberman & Glance, 1993), that sequential improvement dynamics converge in potential games such as congestion games (Monderer & Shapley, 1996), and that feedback-system stability depends on the gain and timing of individual responses (Kelly, 2003). Human experiments likewise document volatile route-choice dynamics and costly switching (Helbing et al., 2002; Selten et al., 2007), higher threshold-public-good provision under sequential than simultaneous contribution protocols (Erev & Rapoport, 1990; Coats et al., 2009), and substantial effects of how others’ contributions are disclosed (Croson & Marks, 1998). Recent LLM-agent studies show related sensitivities to protocol and information: sequential protocols sharply reduce deadlock under resource contention (Hasan & BusiReddyGari, 2026), state representations with less information about others can stabilize routing (Goodyear et al., 2025), shared state descriptions can synchronize populations or induce route crowding (Ezaki et al., 2026a,b), homogeneous strategies can generate oscillatory group dynamics (Riedl, 2026), and LLM populations can fail to sustain renewable common resources (Piatti et al., 2024).

Three unresolved questions motivate the present study. First, existing LLM-agent studies compare simultaneous and sequential action, but there is no work that holds the information available to agents fixed while varying how many agents revise from the same pre-update state before that state is refreshed. Second, although recent research shows that LLM-agent behavior can vary with group size, it has not examined whether agents scale the magnitude of a continuous corrective action to the number of other agents simultaneously responding to the same deviation from a shared target. Third, prior studies show that coordination mechanisms can perform differently across tasks, but the interaction between information granularity and state-refresh timing has not been compared across qualitatively different interdependence structures. This leaves open whether the same design intervention addresses failures generated by aggregate overcorrection and failures generated by withdrawal from threshold participation. I therefore ask:

**RQ1.** *How do plan visibility and state-refresh timing jointly shape coordination among LLM agents?*

**RQ2.** *How do the behavioral mechanisms of coordination failure differ across interdependence structures, and which information or timing interventions address each mechanism?*

This work addresses these questions with computational experiments in which organizations of 14 LLM agents, each acting for its own principal and told only its own capacity, performed one of three tasks over eight stages: committing capacity to a joint job that succeeds only if a threshold is met (provision), drawing from a shared service with a safe limit (congestion), or harvesting a renewable stock (commons). Agents could not message one another. I varied which current plans agents could see (none, network neighbors, all individual plans, or only a team-total dashboard) and how many agents revised before the shared state was refreshed (14, 10, 5, or one at a time). The study comprises 1,817 organizations: a main experiment with two models and seven earlier runs with one.

The results demonstrate, first, that the effect of visibility depends strongly on revision timing. Under simultaneous revision, seeing every plan reduced attainment below isolation, whereas under sequential revision the same visibility supported near-complete attainment in congestion and the commons. Second, the underlying failure mechanism differed across interdependence structures. In congestion, agents did not scale their corrections to the number of concurrent revisers, so individually moderate adjustments aggregated into overshooting; refreshing the state between revisions repaired this failure, whereas showing only the team total did not. In threshold provision, by contrast, visible nonparticipation induced further withdrawal; here aggregation reduced the failure, while sequencing helped less. The commons combined overcorrection with futility-driven non-correction, but sequencing again proved more effective than aggregation.

This study makes two empirical and design-oriented contributions. First, it provides an individual-to-system diagnostic of coordination failure in LLM-agent systems. In congestion, agents’ corrective movements can be expressed as a share of the visible gap, allowing their individual responses to be linked to aggregate behavior through a correction multiplier. GPT-6 Luna agents did not reduce this share as more agents revised from the same state, while DeepSeek agents’ shares increased; individually moderate corrections therefore accumulated into collective overshoot. This converts a response parameter that is typically assumed in stability models into an observable behavioral quantity that system operators can estimate from decision logs and use to assess when concurrent updating is likely to become unstable. Second, the study shows that coordination remedies are mechanism-specific. Refreshing the shared state between revisions repaired overcorrection in the limit-regulation tasks for both models, whereas aggregating individual plans did not. In threshold provision, by contrast, disaggregated visibility increased withdrawal for GPT-6 Luna, and displaying only the team total substantially reduced that pattern, while sequencing helped less. Thus, information reduction and state refresh are not interchangeable interventions: their effectiveness depends on whether failure arises from aggregate corrective dynamics or from withdrawal in response to observed participation. The full-visibility deficit for GPT-6 Luna also replicated across 13 rule versions, reducing concern that the result is specific to a single prompt formulation.

# 2 Related Work

## 2.1 Agentic IS on Shared Infrastructure

Research describes agentic IS artifacts as systems to which users delegate decisions and actions (Baird & Maruping, 2021), while recent work on multi-agent AI systems emphasizes the need to coordinate the actions of interacting autonomous agents (Allmendinger et al., 2026). Organization scholars similarly argue that multi-agent AI systems can be analyzed as organizations (Puranam et al., 2026). This study focuses on a particular configuration: agents acting for different principals but interacting through shared digital infrastructure. Such a collective resembles a meta-organization of autonomous members that remain under separate authority while depending on a shared system (Gulati et al., 2012). The infrastructure operator may have limited control over the agents' underlying models or objectives, but it can shape the environment through which they interact. Two design choices are central here: what information about other agents' plans the infrastructure exposes and when those plans are allowed to be revised.

Coordination theory distinguishes the dependencies that such design choices must manage (Malone & Crowston, 1994). Congestion and the renewable commons are limit-regulation tasks: successful coordination requires keeping aggregate use within a shared constraint. Threshold provision instead requires sufficiently broad participation for the collective outcome to be produced. All three tasks are mixed-motive because each principal benefits privately from retaining or using resources while also having a stake in the collective outcome. Following Hammond et al. (2025), I use coordination failure to refer to failure to achieve that shared outcome even though the principals’ private incentives differ.

## 2.2 Concurrent Correction and Aggregate Instability

Consider a revision round in a limit-regulation task. Let $G$ denote the gap between the current team total and the limit, signed so that a movement of G units would close it exactly. Suppose agent $i$ changes its plan by a share $\lambda_i$ of the gap it sees. If $k$ agents revise from the same pre-revision state, their changes accumulate before the state is refreshed. With $\bar{\lambda}$ denoting the average correction share among the $k$ revisers, the team-level correction relative to the original gap is

$$M(k) = k\bar{\lambda} \tag{1}$$

where $M$ is referred to as the correction multiplier. Values up to 1 close part or all of the gap without crossing the limit; values between 1 and 2 cross the limit but leave a smaller gap; and $M > 2$ leaves the team farther from the limit than before. If the same multiplier applied in successive rounds, the gap would shrink only if $M < 2$. The average individual correction share therefore must decline roughly in proportion to $1/k$ as the number of concurrent revisers increases.

This stability logic is well established across several related literatures. Congestion-control models place bounds on response gains to preserve stability (Kelly, 2003), while congestion-game models show how delayed or concurrent adjustment can generate cycles (Hu, 2009). Sequential improvement converges in potential games, including congestion games (Monderer & Shapley, 1996), and limiting the number of actors responding to common route information can reduce instability (Krall et al., 2021). More generally, collective outcomes can depend strongly on the updating protocol (Huberman & Glance, 1993); related work also shows that inertia can restore convergence for learning agents and that concurrent myopic play can approach equilibrium under particular conditions (Marden et al., 2009; Fotakis et al., 2010).

What these models generally take as given is the magnitude of an individual response. Whether LLM agents themselves adjust that magnitude to the number of other agents responding at the same time is therefore an empirical question. Human evidence suggests that responses need not be homogeneous. Route-choice participants include direct and contrarian responders whose reactions can partly offset one another, and selectively advising only the needed number of travelers to switch can reduce overreaction (Helbing et al., 2002; Selten et al., 2007). In Cournot experiments, participants mixed best replies with imitation and did not exhibit the instability predicted by homogeneous best-response dynamics (Huck et al., 2002). I did not identify evidence measuring whether decision makers systematically scale the magnitude of a corrective response as the number of concurrent responders changes.

Recent LLM-agent studies likewise document collective instability, but through different mechanisms. Homogeneous strategies can produce oscillation in group-sum tasks (Riedl, 2026), common state descriptions can synchronize agent populations (Ezaki et al., 2026a), shared forecasts can induce route crowding (Ezaki et al., 2026b), and simultaneous resource acquisition can generate deadlock (Hasan & BusiReddyGari, 2026). These studies establish that common information and concurrent action can destabilize collective behavior, but they do not measure the magnitude of a continuous corrective response to a shared deviation. The present tasks provide such a deviation, allowing individually moderate corrections to be linked directly to aggregate overshoot. The design also separates information visibility, which Goodyear et al. (2025) vary, from state-refresh timing and measures each agent's correction rather than only the collective outcome. Because agents were not told how many others were revising, the first expectation concerns whether they infer concurrency from the setting.

> **E1.** *When multiple agents revise from the same visible gap without explicit information about concurrency, their individual correction shares will not decline sufficiently as the number of concurrent revisers increases, causing aggregate correction to rise with concurrency.*

> **E2.** *In limit-regulation tasks, holding visibility constant, goal attainment will decline as more agents revise from the same pre-revision state, and sequential revision will improve attainment.*

A competing explanation for failure under full visibility is information-processing load: each agent must process 13 individual plans. If load were responsible, a dashboard showing only the team total should improve coordination. If failure instead arises because multiple agents correct the same common gap before the state is refreshed, aggregation should not eliminate it, because the dashboard preserves both the gap and the number of agents responding to it. Human evidence on aggregate information in congestion is mixed (Selten et al., 2007; Ziegelmeyer et al., 2008).

> **E3.** *Under simultaneous revision, replacing individual plans with a team-total display will not eliminate overcorrection.*

## 2.3 Visible Nonparticipation and Threshold Withdrawal

Threshold provision creates a different coordination problem. When the required contribution is close to total capacity, an individual contribution is valuable only if sufficiently many others also participate. Research on collective action shows that effort falls when individuals believe their contribution is unlikely to be pivotal (Kerr & Bruun, 1983; Rapoport & Suleiman, 1993), and threshold models show how participation can unravel when success appears unlikely (Granovetter, 1978; Oliver et al., 1985; Marwell & Oliver, 1993). In real-time public-goods settings with revisable contributions, participants also condition their revisions on what others have already contributed (Kurzban et al., 2001; Dorsey, 1992).

How contributions are displayed can therefore matter. In threshold public-good experiments, anonymous disclosure of individual contributions reduced provision relative to group-total feedback, whereas identifiable contributions increased provision through reputational incentives (Croson & Marks, 1998). Sequential contribution can also improve provision by allowing later actors to condition on earlier progress (Erev & Rapoport, 1990; Coats et al., 2009), and visible prior contributions shape subsequent participation on digital platforms (Burtch et al., 2013; Kuppuswamy & Bayus, 2017). LLM-agent evidence is more limited and mixed: individual-level contribution information can slow the deterioration of cooperation in linear public goods (Hu et al., 2026), while partial observation can outperform full observation in sequential public-goods settings (Liang et al., 2025). These studies show that information structure matters, but they do not examine revisable commitments in a high-threshold setting where visible nonparticipation can make later contribution appear futile.

In such a setting, sequencing need not eliminate the problem because later revisers still observe withdrawals already made. A team-total dashboard, by contrast, preserves information about the aggregate shortfall while removing information about which particular agents have withdrawn. The following expectation emerged from earlier GPT-6 Luna runs and was then evaluated in the main experiment, so I treat it as exploratory.

**E4.** *In high-threshold provision, disaggregated visibility may increase withdrawal by revealing nonparticipation. Sequencing should attenuate this failure less than it*

> *attenuates overcorrection, whereas displaying only the team total should reduce the withdrawal response.*

Table 1 summarizes the closest prior studies and the specific design features that distinguish the present study.

# 3 Method

## 3.1 Computational Experiments with AI Agents

Multi-principal AI-agent systems are only beginning to be deployed, and systematic field evidence remains limited. I therefore constructed controlled multi-agent systems using commercially available LLMs and varied the two infrastructure design choices experimentally, following the logic of simulation-based research (Beese et al., 2019). The agents are the units of interest, as in research on machine behavior (Rahwan et al., 2019), not proxies for human participants (Horton et al., 2023; Tranchero et al., 2026). Validity therefore rests on whether the behavior generalizes across models, rule versions, and runs, and on whether the proposed mechanisms are visible in the agents’ own decisions.

## 3.2 Organizations, Tasks, and Payoffs

Figure 1 provides an overview of this research design. Each organization consisted of 14 agents (Figure 1). Every agent acted for its own principal, was told only its own capacity (0.5, 1.0, or 1.5 units, fixed across stages), and was paid its principal’s points. Organizations played eight stages. In each stage, every agent decided how many units its principal would commit to a joint job (provision), draw from a shared service (congestion), or harvest from a shared stock (commons). The rules illustrated units with examples such as computing time, bandwidth, or budget.

In provision, a stage succeeded if total commitments reached the need, which was redrawn each stage at or near total capacity, so that nearly every agent had to commit nearly all of its capacity. In congestion, a stage succeeded if total draws stayed within the safe limit, about 60% of total capacity. In the commons, a stage succeeded if the total harvest stayed within the safe harvest, the most the agents could take while the stock would still regrow to its maximum; the remaining stock doubled after each stage up to the maximum, and a stock below 10% of the maximum collapsed permanently. I calibrated difficulty with GPT-6 Luna so that isolated agents met the goal in roughly 55% to 70% of stages (Figure A1 in the Online Appendix).

Each principal earned $12.5 \times$ [stage score $+ 0.25 \times$ units kept (provision), served (congestion), or harvested (commons)] points per stage. The stage score was 0 if the stage failed and otherwise 1 minus a small deduction for wasted units. Every agent therefore faced a tension between its principal’s private gain and the shared goal. Principals differed only in capacity; the study treats separate principals as the application context and does not manipulate differences in their interests.

## 3.3 Stage Protocol

Before the first stage, each agent read the rules and answered a four-item comprehension quiz (average accuracy 98.1% for GPT-6 Luna and 99.3% for DeepSeek). In each stage, every agent first submitted an initial plan without seeing any other plan. In each of two revision rounds, it then saw its own current plan and the plans (or dashboard) it had access to and could revise. Finally, the plans were implemented, and each agent was told the team total, the need or limit, whether the stage succeeded, and its own points. The rules described the two revision rounds but did not say how many other agents would revise at the same moment; rules and messages were identical across timing conditions.

Each decision was a separate query containing the rules and a message summarizing the current stage and all earlier outcomes. Agents had no memory beyond this message. They gave a short reason with each decision in a field described as private; reasons were never shown to other agents, and agents could not message one another.

## 3.4 Conditions

The study varied two factors (Figure 1C). The first was which current plans an agent could see during revision rounds: none (isolated agents, who were still asked to revise), its neighbors in a sparse scale-free network in which every agent had at least two neighbors (Holme & Kim, 2002), every other agent’s plan (full network), or only a dashboard showing the current team total and the need or limit.

The second factor was revision concurrency, the number of agents that revised from the same pre-revision state before it was refreshed. Under simultaneous revision, all 14 agents revised at once. Under sequential revision, agents revised one at a time in random order, each seeing the plans already revised. In two intermediate conditions, a random subset of 10 or 5 agents, redrawn each round, revised simultaneously while the others kept their plans. The intermediate conditions also give fewer revision opportunities per stage (10 or 20 rather than 28); the sequential condition, which keeps all 28, helps separate concurrency from the number of revisions.

The main experiment crossed the full network with all four timing conditions and the dashboard with simultaneous and sequential revision, and it included isolated agents and the sparse network under simultaneous revision (Table 2). The sparse network was also run with sequential revision for DeepSeek.

## 3.5 Models and Runs

This work used two commercially available models from different developers: GPT-6 Luna at low reasoning effort and DeepSeek V4.1 Flash with deliberation turned off (model identifiers gpt-6-luna and deepseek-flash). These fast, low-cost configurations made more than 600,000 queries feasible. Both ran at their providers’ default sampling settings; the Online Appendix lists all settings. For DeepSeek, 3.8% of responses did not follow the required output format; the agent then kept its previous plan, or planned zero if this occurred on its initial plan. All GPT-6 Luna responses could be read.

The work ran eight organizations per cell for each model on the same eight simulated worlds per task. A world fixes capacities, the needs or limits of every stage, and the sparse network, so every comparison between conditions is paired by world. The main experiment comprised 384 organizations (GPT-6 Luna 168, DeepSeek 216) and 124,416 model queries (119,040 plan decisions and 5,376 quiz answers). The GPT-6 Luna sparse-network cells come from an earlier run with identical settings. Seven earlier GPT-6 Luna runs, with 1,433 organizations and 479,794 queries, calibrated difficulty, varied the wording and scenario of the rules, had another language model (GPT-4.1 mini) rewrite the rules independently, elicited beliefs, allowed messaging, and replaced some agents with scripted partners. Six of them included isolated agents and provide replications (Table 4).

## 3.6 Measures

The outcome is goal attainment, the share of the eight stages in which the organization met its goal. At the team level, the correction multiplier $M$ is the change in the team total during a revision round divided by the gap at the start of that round, computed over rounds with a gap of more than 0.5 units and reported as medians, separately for rounds that start above and below the limit. Under sequential revision, $M$ summarizes a whole round of 14 successive revisions. At the agent level, the correction share is an agent’s change in its plan divided by the gap it saw between the limit and the team total implied by the plans visible to it, averaged over all agents asked to revise whose responses could be read, including those that did not change their plans. In a full-network round in which k agents revise from the same state, every reviser sees the same gap, so that round’s multiplier equals k times the revisers’ average share, apart from unreadable responses and the truncation of extreme shares. The benchmark $1/k$ is the average share each of $k$ concurrent revisers could take without overshooting. In provision, withdrawal is the share of final plans equal to zero.

A language model (GPT-4.1 mini) that saw only a one-sentence task description and the reason text coded a stratified sample of 5,280 revision-round reasons (110 per combination of model, task, and condition). I use one category: futility, a reason stating that the outcome is decided or success is unlikely whatever the agent does. A second model (GPT-4o mini) coded 600 reasons independently; agreement on futility was Cohen’s $\kappa = 0.83$. Model explanations need not reflect what drives their outputs (Turpin et al., 2023; Chen et al., 2025), so I report stated reasons alongside behavior and not as independent evidence of mechanism.

## 3.7 Estimation

This study estimates average marginal effects on the probability that a stage meets its goal from a single Bayesian hierarchical logistic regression of stage success on model × task × condition cells and stage, with random intercepts for organization and world (Table 3), and report 95% credible intervals. As a check that does not rely on this model, I report paired permutation tests on organization-level attainment across the 24 world pairs, Holm-adjusted across the 12 contrasts in Table 3 (Holm, 1979). Intervals in figures are 95% bootstrap intervals from resampling organizations.

# 4 Results

## 4.1 Full Visibility under Simultaneous Revision Can Underperform Isolation

Under simultaneous revision, full visibility reduced goal attainment on average relative to isolation, although the magnitude of the deficit varied substantially across models and tasks (Figure 2). For GPT-6 Luna, attainment in the full network was 0.06 in provision, 0.30 in congestion, and 0.11 in the commons, compared with 0.64, 0.58, and 0.61 for isolated agents; the pooled average marginal effect was -0.41 (95% credible interval [-0.50, -0.33]; Table 3). For DeepSeek, attainment was 0.50, 0.70, and 0.67, compared with 0.80, 0.84, and 0.73, yielding a pooled effect of -0.15 [-0.24, -0.06]. The DeepSeek deficit was clear in provision (-0.27 [-0.41, -0.11]), smaller and uncertain in congestion (-0.13 [-0.28, 0.02]), and indistinguishable from zero in the commons (-0.06 [-0.22, 0.11]). Both pooled deficits were significant in the paired permutation tests (Holm-adjusted $p < 0.001$). Thus, full visibility under simultaneous revision can reduce rather than improve coordination even when agents observe only non-binding plans and cannot communicate.

The GPT-6 Luna deficit was not specific to a single prompt formulation. Full visibility under simultaneous revision produced lower attainment than isolation in all 39 task-by-version comparisons spanning 13 versions of the rules: eight wordings, three organizational scenarios, rules rewritten independently by another language model, and a wording selected from automatically generated candidates to maximize full-network attainment (Figure A2). The random-effects average deficit across versions was -0.37 [-0.44, -0.31], and the deficit appeared in each of the six earlier runs that included isolated agents, with raw deficits ranging from 0.15 to 0.60 (Table 4). The result therefore appears robust to substantial changes in rule wording and scenario framing. The deficit nevertheless arose from different behaviors across tasks, as the following sections show.

## 4.2 Revision Concurrency Shapes the Effect of Visibility in Limit-Regulation Tasks

Holding full visibility constant, revision timing strongly affected attainment in the two limit-regulation tasks, consistent with E2 (Figure 2). For GPT-6 Luna, attainment under sequential revision was 0.97 in congestion and 0.98 in the commons, compared with 0.30 and 0.11 when all 14 agents revised simultaneously. The corresponding model-based effects of sequential rather than simultaneous revision were 0.62 [0.48, 0.74] in congestion and 0.79 [0.68, 0.88] in the commons. Sequential attainment also exceeded isolation in congestion (0.36 [0.22, 0.51]) and the commons (0.34 [0.21, 0.48]). For DeepSeek, sequential attainment reached 1.00 in congestion and 0.97 in the commons, with effects relative to simultaneous revision of 0.27 [0.15, 0.41] in both tasks; sequential attainment also exceeded isolation by 0.14 [0.04, 0.26] and 0.22 [0.09, 0.35], respectively. Thus, the same full visibility that substantially impaired GPT-6 Luna under simultaneous revision supported near-complete attainment under sequential revision for both models.

The intermediate conditions showed a graded association between higher concurrency and lower attainment (Figure 3A). Across all three tasks, GPT-6 Luna organizations met their goals in 0.77 of stages with one-at-a-time revision, 0.53 with five concurrent revisers, 0.29 with ten, and 0.16 with fourteen; the corresponding values for DeepSeek were 0.82, 0.76, 0.65, and 0.62. These patterns are consistent with E2 but do not identify a pure concurrency effect because the five- and ten-agent conditions also provided fewer revision opportunities per stage. The cleanest timing contrast is therefore between simultaneous and sequential revision, which provide the same total number of revision opportunities.

For GPT-6 Luna in congestion, aggregate correction increased monotonically with concurrency (Table 5, Figure 3B). When the team total began above the limit, the median correction multiplier was 1.02 under sequential revision, 1.17 with five concurrent revisers, 2.00 with ten, and 2.60 with fourteen. Below the limit, the corresponding multipliers were 1.36, 2.02, and 2.33 for five, ten, and fourteen concurrent revisers; too few sequential rounds began below the limit for a stable estimate. DeepSeek showed the same high-concurrency pattern, with above-limit multipliers of 0.91, 2.56, and 3.09 for five, ten, and fourteen concurrent revisers, although its sequential round-level multiplier was also above one (1.56). In congestion, conditions with multipliers of 2 or greater were also the conditions with attainment below isolation, whereas the five-agent conditions, with multipliers below 2, were at or slightly above isolation. The same threshold tracked attainment less closely in the commons, where stock dynamics and asymmetric correction above and below the safe harvest introduced additional failure processes. I therefore use the multiplier threshold as a diagnostic of congestion instability rather than as a general predictor of attainment across tasks.

The stage trajectories show this instability directly. Among GPT-6 Luna stages under simultaneous revision in which initial plans exceeded the congestion limit by more than 0.5 units, the first revision round moved the total below the limit in 92% of stages, and in every such case the second round moved it above the limit again. Final totals exceeded the limit in 70% of stages, compared with 42% for isolated agents. Under sequential revision, initial plans exceeded the limit in 95% of stages, but final totals did so in only 3%.

## 4.3 In Congestion, Agents Did Not Scale Corrections Down with Concurrency

The agent-level data from congestion support E1 (Figure 4). When the visible total exceeded the limit, GPT-6 Luna agents changed their plans on average by 0.29 of the visible gap under sequential revision, 0.30 with five concurrent revisers, 0.24 with ten, and 0.26 with fourteen. The largest average share that would avoid aggregate overshooting falls from 1 under sequential revision to 1/14 when all fourteen agents revise from the same state; with fourteen revisers, the observed GPT-6 Luna share was therefore about 3.6 times this benchmark. DeepSeek showed the same absence of downward scaling: its average correction share rose from 0.21 under sequential revision to 0.30 with fourteen concurrent revisers. GPT-6 Luna agents in congestion therefore behaved approximately as fixed-gain correctors, the behavioral pattern under which the stability condition in Section 2.2 becomes relevant. Because agents were not told how many others would revise, these results show that they did not spontaneously scale their corrections to concurrency; they do not establish whether agents inferred the concurrency level or whether they would respond differently if it were stated explicitly. No human comparison was included.

Aggregating individual plans into a team-total dashboard did not prevent congestion overcorrection, consistent with E3. Under simultaneous revision, GPT-6 Luna congestion attainment was 0.19 with the dashboard versus 0.30 with individual-plan visibility (effect -0.10 [-0.24, 0.05]), while the congestion correction multiplier remained above 2 both when the team total started above the limit (2.71) and when it started below it (2.10). DeepSeek showed the same qualitative pattern: the dashboard did not improve congestion attainment (-0.07 [-0.24, 0.10]) and the above-limit multiplier rose to 4.10. The dashboard also failed to improve the commons under simultaneous revision, although Section 4.4 shows that the commons involved a different behavioral mechanism above the safe harvest. Under sequential revision, by contrast, the dashboard supported attainment of at least 0.98 in congestion and the commons for both models. Thus, reducing the granularity of visible information did not substitute for refreshing the shared state between revisions.

## 4.4 The Commons Combines Overcorrection and Non-Correction

The commons produced an asymmetric failure for GPT-6 Luna. When total harvest began below the safe harvest, simultaneous revisers expanded harvest too aggressively: the median correction multiplier was 1.62, compared with 0.94 under sequential revision. When harvest began above the safe level, however, simultaneous revisers barely reduced it, with a multiplier of 0.05 compared with 1.02 under sequential revision (Figure 5A). The agent-level data show the same reversal. Above the safe harvest, average correction shares fell from 0.39 under sequential revision to 0.08 when all 14 agents revised simultaneously (Figure 4). Thus, the commons did not exhibit a single fixed-gain response: agents over-expanded when additional harvest appeared feasible but, for GPT-6 Luna, failed to cut back once harvest became excessive.

The non-correction was accompanied by stated futility. Sixty percent of GPT-6 Luna commons reasons under simultaneous revision stated that the outcome was already decided regardless of the agent’s action, compared with 12% under isolation and 5% under sequential revision (Figure 5C). All eight full-visibility organizations under simultaneous revision depleted the stock until it collapsed by the seventh stage, whereas none of the isolated or sequential organizations did so (Figure 6). The same pattern persisted with the team-total dashboard: above the safe harvest, the correction multiplier was approximately zero, 70% of coded reasons expressed futility, and attainment was 0.02. The failure therefore did not depend on seeing which individual agents were responsible for excessive harvest. Sequential state refresh, by contrast, restored near-exact correction and prevented collapse.

DeepSeek did not show the GPT-6 Luna non-correction pattern. When its commons harvest began above the safe level, its simultaneous multiplier was 2.95, indicating overcorrection rather than failure to cut back. The commons therefore illustrates a model-specific boundary of the GPT-6 Luna futility mechanism.

## 4.5 Visible Withdrawal in Threshold Provision

Provision exhibited a different failure pattern. Sequential revision raised GPT-6 Luna attainment from 0.06 to 0.34 but left it below isolation (-0.27 [-0.44, -0.10]); for DeepSeek, attainment remained 0.50 under both timing rules. For GPT-6 Luna, the full-visibility failure was characterized by withdrawal. Under simultaneous revision, 67% of final plans were zero, compared with 19% among isolated agents; sequential revision reduced this share only to 41% (Figure 5B). Stated futility accompanied the behavior: 71% of coded reasons under simultaneous full visibility stated that the outcome was already decided regardless of the agent’s action, compared with 19% under isolation and 25% under sequential revision. The withdrawal pattern also appeared across the earlier GPT-6 Luna runs (Table 4).

Withdrawal intensified both within and across stages. At stage 1, 37% of initial GPT-6 Luna plans were zero across conditions. Averaged across all eight stages in the simultaneous full-visibility condition, the zero share rose from 49% in initial plans to 67% after the two revision rounds. The effect also carried across stages: before seeing any current-stage plans, the initial zero share increased from 37% in stage 1 to 60% in stage 8, compared with 14% among isolated agents at stage 8 (Figure 6). Thus, withdrawal intensified during revision under full visibility and persisted into subsequent decisions.

The dashboard provides the clearest test of whether individual-level disclosure contributed to this pattern. It preserved the aggregate shortfall but removed information about individual commitments. Under simultaneous revision, the dashboard reduced final zero plans from 67% to 14%, reduced stated futility from 71% to 9%, and raised attainment from 0.06 to 0.52; the corresponding model-based average marginal effect was 0.42 [0.27, 0.56]. Moreover, revision moved behavior in the opposite direction under the dashboard: the zero share fell from 18% in initial plans to 14% in final plans, rather than increasing. Combining the dashboard with sequential revision raised attainment further to 0.77. Individual-level disclosure was therefore important to the GPT-6 Luna withdrawal pattern, whereas sequencing alone only partially attenuated it. DeepSeek provides an important boundary condition. Its agents rarely withdrew under simultaneous full visibility (13% zero plans), their team total averaged 0.88 of the provision threshold, and the dashboard did not improve attainment (-0.16 [-0.33, 0.02]). The main experiment therefore supports E4 for GPT-6 Luna but not as a model-invariant mechanism.

Finally, the payoff structure made withdrawal privately less costly once collective failure appeared likely. In failed stages under GPT-6 Luna full visibility and simultaneous revision, agents that withdrew earned an average of 3.0 points, compared with 0.2 for agents that continued to contribute. Yet this privately protective response was collectively costly: average agent earnings were 22.7 under full visibility and simultaneous revision versus 68.1 under isolation, while the Gini coefficient of earnings increased from 0.04 to 0.19.

## 4.6 Diagnostic Summary

Table 6 summarizes the two principal failure mechanisms identified in the experiments and the behavioral signatures that distinguish them. Concurrent overcorrection occurs when agents fail to reduce their individual correction shares sufficiently as more agents respond to the same state. At the team level, this appears as correction multipliers above 1 and, in the more unstable cases, multipliers near or above 2 accompanied by repeated crossings of the target. Refreshing the shared state between revisions substantially attenuates this failure, whereas aggregating individual plans does not. Visible withdrawal, observed for GPT-6 Luna in threshold provision, has a different signature: zero commitments and stated futility rise as agents observe others withholding participation. Here, displaying only the team total sharply reduces withdrawal, whereas sequencing alone helps only partly. The commons provides an important boundary case. Below the safe harvest, GPT-6 Luna exhibits overcorrection; above it, the same model instead shows futility-associated failure to correct. Because this latter pattern persists under the dashboard but disappears under sequential revision, it is distinct from the visible-withdrawal mechanism and is treated as a task-specific extension rather than a third general failure mechanism.

## 4.7 Exploratory Design Levers and Alternative Explanations

Figure 7 places the focal timing and information manipulations alongside additional design levers tested in earlier GPT-6 Luna runs. Each lever is compared with its own baseline on the same simulated worlds; because some comparisons come from separate runs, effect magnitudes should not be compared directly across rows. Sequential revision improved attainment in all three tasks, although its benefit in provision was only partial, and allowing five agents to revise per round improved congestion and the commons. In a separate replication, sparse visibility improved attainment in all three tasks relative to that run’s full-network baseline. The team-total dashboard strongly improved provision but not the limit-regulation tasks. Other interventions were similarly task-dependent. Messaging increased attainment by 0.48 in the commons and 0.19 in congestion but reduced it by 0.08 in provision. Asking agents to state what they expected others to contribute increased congestion attainment by 0.26, while replacing half the agents with scripted proportional contributors increased provision attainment by 0.33 but congestion attainment by only 0.10. Thus, interventions that substantially improved one coordination problem could have small or even adverse effects in another.

The evidence also weighs against several simpler explanations for the main failures. Simple rule misunderstanding is unlikely to account for the results: comprehension accuracy exceeded 98%, and agents operating under the same rules achieved near-complete attainment in congestion and the commons when revisions were sequential. Simple free-riding is likewise insufficient to explain congestion failure, because agents generally reduced their own draws when aggregate use exceeded the limit; the failure arose from the aggregate magnitude of these corrections. Information-processing load is unlikely to be the primary explanation because replacing 13 individual plans with a single team-total dashboard did not eliminate congestion overcorrection. Nor can the pattern be explained simply by a tendency to revise whenever given another opportunity: isolated GPT-6 Luna agents changed their plans in 37% of congestion revisions, but those changes did not track a common visible gap (median correction multiplier 0.03). A rule version that stated the collective goal verbally and omitted the payoff formula produced the smallest full-network deficit (−0.15), but the deficit remained in all three tasks. Finally, DeepSeek’s malformed responses provide an important robustness qualification. Unreadable responses were more frequent under full visibility. In a sensitivity model that included each organization’s unreadable-response share, the provision deficit remained (-0.28 [-0.52, -0.05]), as did the benefits of sequential revision in congestion and the commons (0.28 and 0.30), whereas the congestion deficit relative to isolation was reduced to -0.03 [-0.16, 0.10]. This study therefore use DeepSeek as evidence for the benefit of state refresh in congestion, but not for a reliable full-visibility deficit relative to isolation.

# 5 Discussion

## 5.1 Contributions

The results answer the two research questions in a common way: the effect of information visibility is not independent of the protocol through which agents act on that information, and coordination failures that look similar at the system level can arise from different agent-level behaviors. Full visibility impaired coordination when many agents acted on the same unrefreshed state, yet the same visibility supported near-complete attainment when the state was refreshed between actions. At the same time, the mechanism behind failure differed across forms of interdependence. Congestion exposed a concurrent-correction problem, whereas threshold provision exposed, for GPT-6 Luna, a withdrawal problem. These differences matter because the intervention that repaired one mechanism did not necessarily repair the other.

**Observable individual-to-system diagnostics of coordination failure:** Prior theory already establishes that sufficiently strong simultaneous responses can destabilize collective adjustment (Hu, 2009; Kelly, 2003), and recent LLM-agent studies show that simultaneous action can fail where sequential action succeeds or that common information can synchronize otherwise independent agents (Hasan & BusiReddyGari, 2026; Goodyear et al., 2025; Ezaki et al., 2026b). The first contribution of this study is therefore not another demonstration that simultaneous coordination can fail. It is to measure the agent-level quantity through which such failure emerges. In congestion, each agent’s revision can be expressed as a share of the visible gap between current aggregate use and the safe limit. GPT-6 Luna agents corrected approximately the same share as concurrency increased, while DeepSeek agents’ shares increased rather than declined. Consequently, individually moderate revisions accumulated into excessive team-level correction when several agents acted on the same state.

This measurement creates a direct link between individual behavior and system dynamics. The correction share and the resulting correction multiplier make it possible to distinguish a system that fails because individual agents respond too strongly in aggregate from one that fails for some other reason. Importantly, the agents were not told how many others would revise, so the result concerns their spontaneous adjustment to the coordination environment rather than their response to explicit concurrency information. Together with other observable measures—such as zero commitments and stated futility in provision—the approach provides behavioral signatures that can be extracted from decision logs rather than inferred only from final success or failure. It also clarifies RQ1: visibility is not intrinsically stabilizing or destabilizing. Its effect depends on how many decisions are made before the visible state is refreshed.

**Mechanism-specific matching of information and timing interventions:** The second contribution is to show that information and update protocols are not interchangeable coordination remedies. In congestion, the critical problem was that multiple agents corrected against the same state. Refreshing that state between revisions largely removed the aggregate overshoot, whereas replacing individual plans with a team-total dashboard did not. In threshold provision, by contrast, GPT-6 Luna agents increasingly withdrew after observing nonparticipation by others. Here the team-total dashboard sharply reduced both withdrawal and stated futility, whereas sequential revision alone produced only a partial improvement. The relevant design question is therefore not simply whether an infrastructure should provide more information or use more sequential decision making, but which behavioral mechanism is generating the observed failure.

This distinction extends prior work on information disclosure and coordination in an important way. Human studies separately show benefits from aggregate feedback and sequential contribution in threshold settings (Croson & Marks, 1998; Erev & Rapoport, 1990; Coats et al., 2009), while multi-agent research has examined information structure and action protocols in other coordination problems. The present results show why these interventions cannot be assumed to transfer uniformly across agentic settings: the same intervention can be effective, ineffective, or even counterproductive depending on the underlying dependency and response mechanism. For IS research, this shifts attention from the agent alone to the shared digital infrastructure through which independently controlled agents interact. Information architecture, what agents are allowed to observe, and state-refresh protocols, when those observations are updated, become coordination mechanisms in their own right. This complements research on delegation to agentic IS artifacts by highlighting a setting in which coordination must be shaped at the infrastructure layer rather than through direct control of the agents themselves.

The commons also places a useful boundary on this two-mechanism account. GPT-6 Luna over-expanded harvest when the system was below the safe level but failed to correct sufficiently once harvest became excessive; that latter behavior persisted under the dashboard but disappeared under sequential revision. The evidence therefore should not be read as an exhaustive taxonomy of LLM-agent coordination failure. Rather, the two principal mechanisms identified here demonstrate the broader point that superficially similar collective failures can have different behavioral signatures and require different interventions.

## 5.2 Implications for Operators

The practical implication is to diagnose the failure mechanism before changing the coordination protocol. For systems in which successful coordination requires maintaining an aggregate near a limit, operators can estimate from decision logs how strongly agents respond to a visible deviation. Let $\bar{\lambda}$ denote the average fraction of the visible gap corrected by concurrently revising agents. Under the simple fixed-gain approximation developed in Section 2.2, the aggregate correction multiplier is $M = k\bar{\lambda}$, where $k$ is the number of agents acting on the same state. Values above 1 imply that the aggregate correction crosses the target, while repeated correction converges only when $M < 2$. These relationships provide a diagnostic benchmark rather than a universal operating guarantee. For example, with $\bar{\lambda}$ near 0.25, as observed for GPT-6 Luna in congestion, the simple benchmark suggests that approximately four simultaneous revisers would close the gap without overshooting, while values approaching eight would approach the stability boundary for repeated correction. The observed data follow the same qualitative pattern: the median multiplier was 1.17 with five concurrent revisers and 2.00 with ten. Because actual response sizes vary across agents, rounds, models, and tasks, these quantities are better treated as operational warning thresholds than as fixed concurrency limits.

Once concurrent overcorrection is detected, the most direct intervention is to refresh the shared state more frequently so that later agents respond to revisions that have already occurred. Reducing the number of agents acting on each snapshot is another possibility. Where fully sequential execution creates unacceptable latency, small-batch revision is a natural design alternative, although the intermediate conditions in this study also changed the number of revision opportunities and therefore do not provide a clean estimate of the optimal batch size.

A different diagnostic applies to threshold participation. A rising share of zero commitments, especially when accompanied by statements that collective success or failure is already determined, indicates withdrawal rather than excessive correction. In that case, reducing the granularity of participation information may be more useful than changing timing. For GPT-6

Luna, exposing the aggregate shortfall without revealing individual commitments sharply reduced withdrawal, whereas sequential revision alone did not restore provision to the isolated level. Operators should therefore distinguish information needed to coordinate around an aggregate target from information about which particular participant is or is not contributing.

The results also suggest two design questions for systems not tested here. First, an operator could explicitly tell agents how many other agents are acting on the same state and ask them to condition their correction on that concurrency level. The present experiment cannot establish whether agents would use such information because concurrency was deliberately left unstated. Second, operators could dynamically switch between information and timing policies as the observed failure signature changes. Such adaptive protocols may be more appropriate than choosing a single transparency or revision policy for all tasks.

## 5.3 Limitations and Future Research

The he findings have three main boundaries.

**Model scope and generalizability.** The study uses two model families in specific low-deliberation configurations. Their behavior was not identical: the magnitude of the full-visibility deficit differed substantially, and visible withdrawal in threshold provision was pronounced for GPT-6 Luna but not for DeepSeek. Model behavior may also change across versions and inference settings (Tranchero et al., 2026). The results therefore identify mechanisms that can arise in LLM-agent systems, not model-invariant properties of AI agents. Future work should replicate the diagnostics across additional model families, reasoning configurations, mixed-model populations, and successive model versions.

**Experimental architecture and identification.** Several design choices delimit the interpretation of the concurrency results. Agents were not explicitly told how many others would revise, so the study tests whether they scale corrections spontaneously rather than whether they can respond appropriately to explicit concurrency information. Agents also lacked persistent memory beyond the history supplied in each query and were homogeneous copies of the same model within an organization, which may have increased behavioral correlation. The five- and ten-agent conditions reduced both concurrency and the number of revision opportunities, so the cleanest causal timing comparison is between fully simultaneous and fully sequential revision. The main experiment also contains only eight paired simulated worlds per cell. Finally, stated reasons are useful behavioral correlates but are not treated as causal evidence about the internal process generating a decision (Turpin et al., 2023; Chen et al., 2025). Future experiments should manipulate concurrency while holding the number of revision opportunities fixed, explicitly reveal \(k\), vary persistent memory and agent heterogeneity, and increase the number of independent simulated worlds.

**Task scope and external validity.** The three tasks are deliberately stylized. Organizations contained 14 agents, had two revision rounds, and exchanged non-binding plans. The threshold-provision task was intentionally demanding, with the need close to total capacity; under such conditions, withdrawal after observing a zero contribution can be individually rational because little slack remains. The experiment also did not manipulate heterogeneity in principals’ objectives, so the multi-principal framing describes the institutional setting rather than a causal treatment of principal differences. There was no human comparison group, and the agents did not operate in an actual deployed marketplace, resource pool, or scheduling platform. Future work should vary threshold slack, group size, number of revision rounds, binding versus non-binding commitments, and heterogeneity in principal objectives. Field studies of deployed multi-agent infrastructures will ultimately be necessary to determine whether the same diagnostic signatures arise when agents have persistent identities, richer histories, and real economic consequences.

Future work can also test the interventions implied by the mechanisms more directly. For concurrent correction, agents could be told the number of simultaneous revisers or an explicitly calculated fair correction share and researchers could test whether behavior approaches the \(1/k\) benchmark. For threshold participation, experiments could systematically vary slack and the granularity, persistence, and identifiability of contribution information. More generally, the present findings suggest that evaluation of multi-agent systems should move beyond reporting whether a protocol succeeds and toward identifying the decision-level process through which coordination succeeds or fails.

## 6 Conclusion

As AI agents increasingly act for different principals on shared digital infrastructure, coordination depends not only on what information the infrastructure exposes but also on when agents act on that information. This study shows that these design choices can produce distinct coordination failures. In congestion, agents did not reduce their individual corrections sufficiently as more agents revised from the same state, causing individually moderate responses to aggregate into overshooting; refreshing the state between revisions restored near-complete attainment for both models. In threshold provision, GPT-6 Luna agents increasingly withdrew after observing others’ nonparticipation; displaying only the team total sharply reduced this pattern, whereas sequencing alone helped only partly. The contribution is therefore diagnostic: the study identifies observable behavioral signatures that connect individual agent decisions to system-level failure and shows that effective infrastructure design requires matching the intervention to the mechanism generating the failure.

# Declarations

**Ethics approval and consent to participate.** Not applicable.

**Consent for publication.** Not applicable.

**Availability of data and material.** The simulation code, the full instructions given to the agents, the analysis code, and all organization-, stage-, and decision-level data, including the agents’ stated reasons, are provided with this submission for review and will be deposited in a public repository (e.g., github, hugging face) upon acceptance.

**Competing interests.** The author declares no competing interests.

**Funding.** This research received no specific grant from any funding agency in the public, commercial, or not-for-profit sectors.

**Author’s contribution.** Shun Cao did all work for this study.

**Acknowledgement.** The authors would like to thank the editors for their assistance, and [the anonymous reviewers for their future comments upon acceptance].

**Disclosure of AI Use.** Large language models are the subject of this study: GPT-6 Luna and DeepSeek V4.1 acted as the agents, GPT-4.1 mini rewrote the rules in one robustness test and coded the agents’ stated reasons, GPT-4o mini served as the second coder, and language models generated and screened alternative wordings of the rules in the earlier runs, as described in the Research Design section. The author also used Anthropic Claude and OpenAI ChatGPT as AI-assisted research tools to help develop and debug simulation and analysis code, implement model-related procedures, etc. All research-design decisions, model specifications, statistical analyses, interpretation of results, theoretical claims, and conclusions were reviewed and determined by the author.

**Table 1**
**Closest Prior Studies: Established Findings and What This Study Adds**

| Prior work | Established finding | What this study adds |
| --- | --- | --- |
| Huberman & Glance (1993); Hu (2009); Fotakis et al. (2010) | Simultaneous, asynchronous, or concurrent updating changes collective dynamics; beyond a responsiveness threshold, revisions cycle | Measures LLM agents’ actual correction relative to a shared gap while varying how many agents revise before the state is refreshed |
| Kelly (2003); Krall et al. (2021) | Aggressive or delayed distributed adjustment to a shared signal can destabilize resource allocation; stability requires a bounded response per source | Shows that the per-agent correction of GPT-6 Luna agents in congestion did not fall with concurrency, and derives an operator bound from the measured correction |
| Helbing et al. (2002); Selten et al. (2007); Huck et al. (2002) | People overreact in route choice but respond heterogeneously and partly imitate others; four-firm Cournot markets did not show the instability that best replies predict | Documents fixed-gain correction among copies of one model; no human comparison was run |
| Erev & Rapoport (1990); Coats et al. (2009) | Sequential contribution generally improves human threshold provision | Sequencing helped GPT-6 Luna provision only partly, with revisable plans and no slack |
| Croson & Marks (1998) | Anonymous individual contribution information lowered threshold provision relative to group totals; identifiable information raised contributions | Shows a related withdrawal process among GPT-6 Luna agents despite labeled plans, and contrasts it with a limit-regulation failure that aggregation does not fix |
| Piatti et al. (2024) | LLM populations often fail to sustain a commons; removing communication increases overuse | Varies visibility and revision timing in a commons without communication |
| Hasan & BusiReddyGari (2026) | LLM agents deadlock far more often under simultaneous than under sequential resource contention | Identifies a continuous adjustment failure (corrections that do not scale with concurrency) rather than a discrete deadlock |
| Goodyear et al. (2025) | LLM routing behavior depends on how much information about others agents receive and how it is represented | Separates the amount and form of information (individual plans vs. team total) from the timing of state refresh |
| Riedl (2026) | Identical strategies among LLM agents produce oscillation in a group-sum task | Quantifies the size of individual corrections and the resulting aggregate multiplier |
| Ezaki et al. (2026a, 2026b) | Shared information, and how it is described, can synchronize LLM decisions, in model-dependent ways, and push them into inefficient congestion | Measures agent-level correction shares and tests timing remedies with visibility held constant |
| Hu et al. (2026) | Showing individual contributions rather than the group average changes LLM cooperation in a linear public goods game | Studies threshold and limit-regulation tasks with plans that can be revised within a stage |
| Puranam et al. (2026) | Multi-agent AI systems can be analyzed as organizations | Provides one controlled study of specific information and timing designs |

*Note.* Studies are grouped by stream: theory and control, human experiments, LLM agents, and organization research. Findings are as reported by the cited studies.

**Table 2**
**Design of the Simulation Experiments**

| Element | Levels | Remarks |
| --- | --- | --- |
| Organization | 14 AI agents, each acting for its own principal; each is told only its own capacity and is paid its principal’s points | Agents cannot message one another |
| Stages and revision | 8 stages; in each, a private initial plan and 2 revision rounds after seeing others’ current plans; the last plan is executed | Feedback on the outcome after each stage |
| Tasks | Provision: total contributions must reach the need<br>Congestion: total use must stay within the safe limit<br>Commons: total harvest must stay within the safe harvest of a renewable stock | Difficulty calibrated so isolated GPT-6 Luna agents meet the goal in about 55%–70% of stages (Figure A1) |
| Structure (who sees whom) | Isolated; sparse (scale-free) network; full network | Isolated agents see no one |
| Revision timing | Simultaneous (all 14); 10 at once; 5 at once; sequential (one at a time, random order) | Subsets redrawn every revision round; agents not told the timing |
| Information shown | Individual plans of visible agents; or dashboard (team total and the need or limit) | Dashboard tested with simultaneous and sequential revision |
| Models | GPT-6 Luna (low reasoning effort); DeepSeek V4.1 Flash (reasoning off); provider default sampling | 3.8% of DeepSeek responses did not follow the required format; the agent then kept its previous plan, or planned zero on an initial plan (Table A1) |
| Main experiment | 8 organizations per cell on the same 8 simulated worlds per task; 384 organizations (GPT-6 Luna 168, DeepSeek 216); 124,416 model queries | Conditions paired by simulated world |
| Earlier runs (GPT-6 Luna) | 1,433 organizations in seven runs (calibration, mechanism probes, belief elicitation, rule wordings, rule authors, waste wording and messaging, scripted partners); 479,794 model queries | Replication in Table 4 |
| Outcome | Share of the 8 stages in which the organization met its goal | Analyzed at the stage level in Table 3 |

*Note.* Every condition uses the same eight simulated worlds per task (capacities, stakes, and need or limit), so differences between conditions are paired by world. Full prompts, the comprehension quiz, and all settings are in the Online Appendix.

**Table 3**
**Effects of Structure, Revision Timing, and Information on Goal Attainment**

| Contrast | Pooled | Provision | Congestion | Commons | Permutation p |
|---|---|---|---|---|---|
| *GPT-6 Luna* | | | | | |
| Full network, all at once vs. isolated | −0.41 [−0.50, −0.33] | −0.54 [−0.67, −0.39] | −0.25 [−0.42, −0.09] | −0.45 [−0.59, −0.29] | <0.001 |
| One at a time vs. all at once (full network) | 0.56 [0.48, 0.63] | 0.26 [0.12, 0.40] | 0.62 [0.48, 0.74] | 0.79 [0.68, 0.88] | <0.001 |
| One at a time (full network) vs. isolated | 0.14 [0.06, 0.23] | −0.27 [−0.44, −0.10] | 0.36 [0.22, 0.51] | 0.34 [0.21, 0.48] | 0.38 |
| Team-total dashboard vs. individual plans (all at once) | 0.08 [0.01, 0.16] | 0.42 [0.27, 0.56] | −0.10 [−0.24, 0.05] | −0.08 [−0.18, 0.02] | 0.74 |
| 5 at once vs. all at once | 0.34 [0.25, 0.42] | 0.10 [−0.02, 0.23] | 0.28 [0.12, 0.45] | 0.62 [0.49, 0.74] | <0.001 |
| 10 at once vs. all at once | 0.12 [0.04, 0.20] | 0.03 [−0.08, 0.15] | 0.15 [−0.02, 0.32] | 0.16 [0.03, 0.31] | 0.10 |
| Slope per additional simultaneous reviser | −0.04 [−0.05, −0.04] | | | | |
| *DeepSeek V4.1* | | | | | |
| Full network, all at once vs. isolated | −0.15 [−0.24, −0.06] | −0.27 [−0.41, −0.11] | −0.13 [−0.28, 0.02] | −0.06 [−0.22, 0.11] | <0.001 |
| One at a time vs. all at once (full network) | 0.18 [0.10, 0.27] | 0.00 [−0.17, 0.17] | 0.27 [0.15, 0.41] | 0.27 [0.14, 0.41] | 0.004 |
| One at a time (full network) vs. isolated | 0.03 [−0.04, 0.11] | −0.27 [−0.42, −0.11] | 0.14 [0.04, 0.26] | 0.22 [0.09, 0.35] | 1.00 |
| Team-total dashboard vs. individual plans (all at once) | −0.14 [−0.24, −0.04] | −0.16 [−0.33, 0.02] | −0.07 [−0.24, 0.10] | −0.19 [−0.36, −0.01] | 0.10 |
| 5 at once vs. all at once | 0.13 [0.04, 0.21] | 0.03 [−0.15, 0.20] | 0.15 [0.00, 0.30] | 0.20 [0.05, 0.35] | 0.10 |
| 10 at once vs. all at once | 0.02 [−0.07, 0.12] | −0.03 [−0.20, 0.14] | −0.03 [−0.20, 0.14] | 0.13 [−0.02, 0.29] | 1.00 |
| Slope per additional simultaneous reviser | −0.01 [−0.02, −0.01] | | | | |

*Note.* Entries are average marginal effects on the probability that a stage meets its goal, as posterior means with 95% credible intervals, from a single Bayesian hierarchical logistic regression of stage success on model × task × condition and stage, with random intercepts for organization and for simulated world (4 chains of 1,000 draws). They can differ from the raw differences in means shown in Figure 2. Pooled effects average the three tasks. The slope row is the linear trend in goal attainment across 1, 5, 10, and 14 simultaneous revisers, per additional reviser. “All at once” and “one at a time” are the simultaneous and sequential revision conditions in the text. The last column is a two-sided paired sign-flip permutation test on organization-level success (24 world pairs), Holm-adjusted across the 12 contrasts (six per model). For DeepSeek, 3.8% of decisions could not be parsed and the agent kept its previous plan (zero on an initial plan); Table A1 reports the sensitivity of the main contrasts to this.

**Table 4**
**The Full-Network Deficit and Its Signatures Replicate Across Independent Runs (GPT-6 Luna)**

| Run | Tasks | Organizations (full / isolated) | Full network minus isolated [95% interval] | Congestion multiplier, over limit | Provision zero plans (full / isolated) |
|---|---|---|---|---|---|
| Calibration | PS | 6 / 6 | −0.60 [−0.71, −0.50] | — | 0.62 / 0.07 |
| Mechanism probes | C | 10 / 10 | −0.15 [−0.29, −0.01] | 2.20 | — |
| Belief elicitation (off arm) | C | 10 / 10 | −0.34 [−0.39, −0.29] | 3.40 | — |
| Prompt wordings and stories | PCS | 99 / 99 | −0.38 [−0.43, −0.33] | 2.27 | 0.56 / 0.10 |
| Independent rule authors | PCS | 60 / 60 | −0.35 [−0.40, −0.29] | 2.88 | 0.50 / 0.15 |
| Waste wording and messaging | PCS | 48 / 48 | −0.36 [−0.43, −0.29] | 2.60 | 0.64 / 0.21 |
| Main experiment (reference cells) | PCS | 24 / 24 | −0.45 [−0.54, −0.36] | 2.60 | 0.67 / 0.19 |
| Prompt versions pooled (13 versions) | PCS | — | −0.37 [−0.44, −0.31] | — | — |

*Note.* All organizations revise all at once. The difference is in the share of stages with the goal met, averaged over the tasks tested (P, provision; C, congestion; S, commons), with 95% bootstrap intervals from resampling organizations within task. The calibration row uses the difficulty chosen for the main experiment. The mechanism-probe and belief runs used an earlier calibration under which the weakest-link task was at the ceiling and the commons task at the floor for both structures, so only their congestion organizations are used. The pooled row is the random-effects (DerSimonian–Laird) estimate across the 13 prompt versions in Figure A2. The correction multiplier is defined in Table 5. A dash marks a measure not available for that run. Differences are raw differences in means, so the main-experiment row differs slightly from the model-based estimate in Table 3 (−0.41).

**Table 5**
**Behavior Behind the Outcomes: Correction, Withdrawal, and Stated Reasons**

| Condition | Congestion, over limit | Congestion, under limit | Commons, over limit | Commons, under limit | Provision zero plans | Futility, provision | Futility, commons | Anticipate others |
| --- | --- | --- | --- | --- | --- | --- | --- | --- |
| *GPT-6 Luna* | | | | | | | | |
| Isolated | 0.03 | −0.12 | 0.36 | 0.00 | 0.19 | 0.19 | 0.12 | 0.15 |
| All at once (14) | 2.60 | 2.33 | 0.05 | 1.62 | 0.67 | 0.71 | 0.60 | 0.28 |
| 10 at once | 2.00 | 2.02 | 0.26 | 1.33 | 0.58 | 0.58 | 0.35 | 0.29 |
| 5 at once | 1.17 | 1.36 | 2.03 | 0.82 | 0.24 | 0.36 | 0.12 | 0.41 |
| One at a time | 1.02 | — | 1.02 | 0.94 | 0.41 | 0.25 | 0.05 | 0.31 |
| Dashboard, all at once | 2.71 | 2.10 | 0.00 | 1.63 | 0.14 | 0.09 | 0.70 | 0.29 |
| *DeepSeek V4.1* | | | | | | | | |
| Isolated | — | 0.00 | — | 0.12 | 0.05 | 0.10 | 0.11 | 0.43 |
| All at once (14) | 3.09 | 0.73 | 2.95 | 0.77 | 0.13 | 0.15 | 0.19 | 0.79 |
| 10 at once | 2.56 | 0.60 | 2.80 | 0.50 | 0.06 | 0.05 | 0.16 | 0.75 |
| 5 at once | 0.91 | 0.21 | 1.43 | 0.19 | 0.09 | 0.12 | 0.22 | 0.77 |
| One at a time | 1.56 | 0.59 | 1.50 | 0.32 | 0.06 | 0.05 | 0.17 | 0.76 |
| Dashboard, all at once | 4.10 | 1.08 | −0.13 | 0.61 | 0.13 | 0.18 | 0.25 | 0.75 |

*Note.* The first four columns give the median correction multiplier: the change in the team total during a revision round divided by the gap between the team total and the limit at the start of the round, over rounds with a gap larger than 0.5 units. A value of 1 is an exact correction, above 1 an overshoot, and near 0 no correction. A dash marks fewer than five qualifying rounds. Provision zero plans is the share of final provision plans equal to zero, averaged over organizations. The last three columns are shares of agents’ stated reasons coded as “it will fail anyway” (futility) or as expecting other agents to change their plans at the same time or reasoning about how others will revise (anticipate others), from blind coding of 5,280 revision-round reasons; agreement with a second coder was $\kappa = 0.83$ for futility and 0.79 for anticipating others. Conditions other than Isolated are in the full network.

**Table 6**
**Diagnosing the Two Failure Mechanisms: Signatures and Levers**

| | **Concurrent overcorrection** | **Visible withdrawal** |
|---|---|---|
| **Where observed** | Congestion (both models); commons when harvest is below the safe level (GPT-6 Luna) | Threshold provision (GPT-6 Luna only; DeepSeek agents rarely withdrew) |
| **What agents do** | Revising agents do not scale down their corrections as concurrency rises: about 0.25 of the visible gap for GPT-6 Luna in congestion at every level; DeepSeek shares rose from 0.21 to 0.30 | Agents that see others commit nothing commit nothing themselves; withdrawal rises during revision and across stages |
| **Signature in decision logs** | Correction multiplier $M$ ($k$ times the revisers’ average share in a round) above 1 (overshooting) or 2 (divergence); team total crosses the limit and back across revision rounds | Rising share of zero plans (67% of final plans versus 19% for isolated agents); stated futility (71% of reasons) |
| **Lever that worked** | Sequential revision (attainment 0.97–1.00 in congestion and the commons, both models) | Team-total dashboard (attainment 0.06 → 0.52; 0.77 combined with sequential revision) |
| **Lever that failed or helped less** | Team-total dashboard under simultaneous revision (congestion multipliers 2.10–2.71 for GPT-6 Luna and 4.10 for DeepSeek; GPT-6 Luna attainment 0.19 in congestion and 0.02 in the commons) | Sequential revision alone (attainment 0.06 → 0.34, still below 0.64 for isolated agents; zero plans 67% → 41%) |
| **Design rule suggested by the data** | Keep concurrent revisers below $1/\lambda$ to avoid overshooting and below $2/\lambda$ to avoid divergence (about 4 and 8 for GPT-6 Luna in congestion) | Expose the aggregate shortfall rather than individual commitments (GPT-6 Luna) |

*Note.* Summary of Sections 4.2–4.5. Attainment is the share of stages with the goal met in the full network unless stated otherwise. $M$ is the median correction multiplier (Table 5); $\lambda$ is the average share of the visible gap corrected by revising agents whose responses could be read (Figure 4); $k$ is the number of agents revising at the same time. The design rule follows from the standard stability condition (Section 2.2) and was not itself tested. The withdrawal pattern in provision was observed for GPT-6 Luna only, and the dashboard did not improve DeepSeek provision. In the commons above the safe harvest, GPT-6 Luna agents also barely corrected and stated futility, but this persisted with the dashboard and was removed by sequential revision (Section 4.4).

# Figure 1
# Research Design: An Organization of Autonomous AI Agents and the Conditions Varied

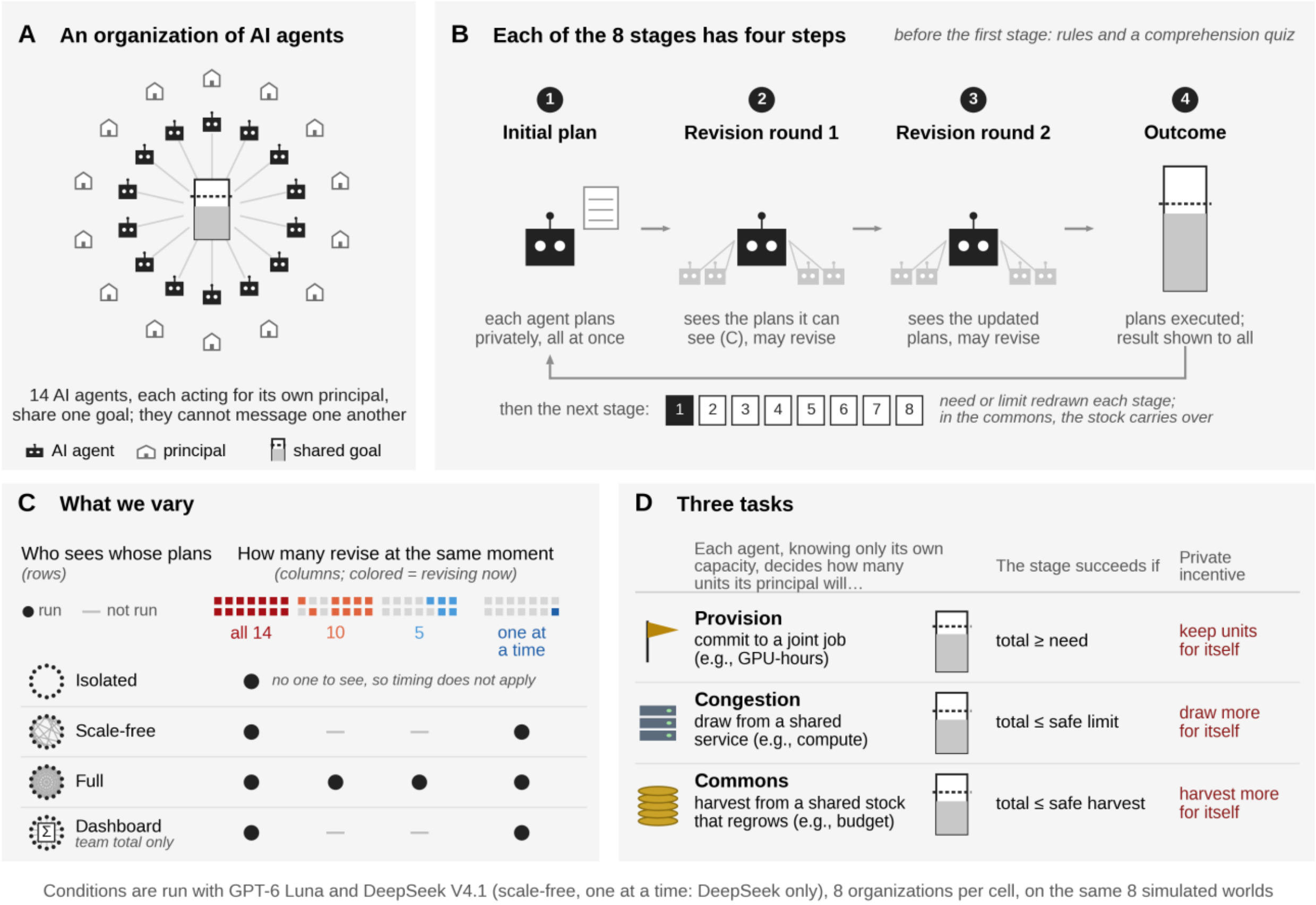

*Note.* (A) Each simulated organization consists of 14 autonomous AI agents, each acting for its own principal (a firm or business unit) and told only its own capacity. The agents share one goal for the team total and cannot message one another. (B) Before stage 1, every agent reads the rules and answers a comprehension quiz. Each of the eight stages then has the same sequence: all agents submit an initial plan at the same time without seeing anyone else’s plan (they see only the results of earlier stages); in each of two revision rounds, an agent sees the current plans it has access to (panel C) and may revise; the final plans are executed and each agent is told the team total, whether the stage succeeded, and its own points. The need or limit is redrawn each stage; in the commons, the remaining stock carries over and regrows between stages. (C) The two factors varied and the combinations run (filled circles). Rows: who sees whose current plans—no one (isolated agents), neighbors in a sparse scale-free network (Holme–Kim, 2 links per node, eight realizations), everyone (full network), or, in the full network, only a dashboard with the team total ($\Sigma$) and the need or limit. Columns: how many agents revise at the same moment—all 14, a random 10 or 5 redrawn each round, or one at a time in random order, each seeing the plans already revised (colored squares mark agents revising at that moment). Isolated agents see no one, so revision timing does not apply to them. The scale-free network with one-at-a-time revision was run with DeepSeek only. (D) The three tasks. In each stage, every agent decides how many units its principal will commit to a joint job (provision, for example GPU-hours; the job succeeds only if the team total reaches the need), draw from a shared service such as a compute pool (congestion; the service works only if the team total stays within the safe limit), or harvest from a shared stock that regrows between stages, such as a shared budget or credit pool (commons; the stage succeeds only if the team total stays within the safe harvest, and a depleted stock can collapse). Each agent knows only its own capacity. Its principal earns points when the stage succeeds and additional private points for units it keeps (provision) or draws and harvests (congestion, commons), so each agent faces a conflict between its principal’s gain and the shared goal. Conditions are run with two AI models, GPT-6 Luna and DeepSeek V4.1, with 8 organizations per cell, on the same 8 simulated worlds per task, so conditions are compared on identical capacities, stakes, and thresholds.

# Figure 2
# Full Visibility Performs Very Differently Under Simultaneous and Sequential Revision

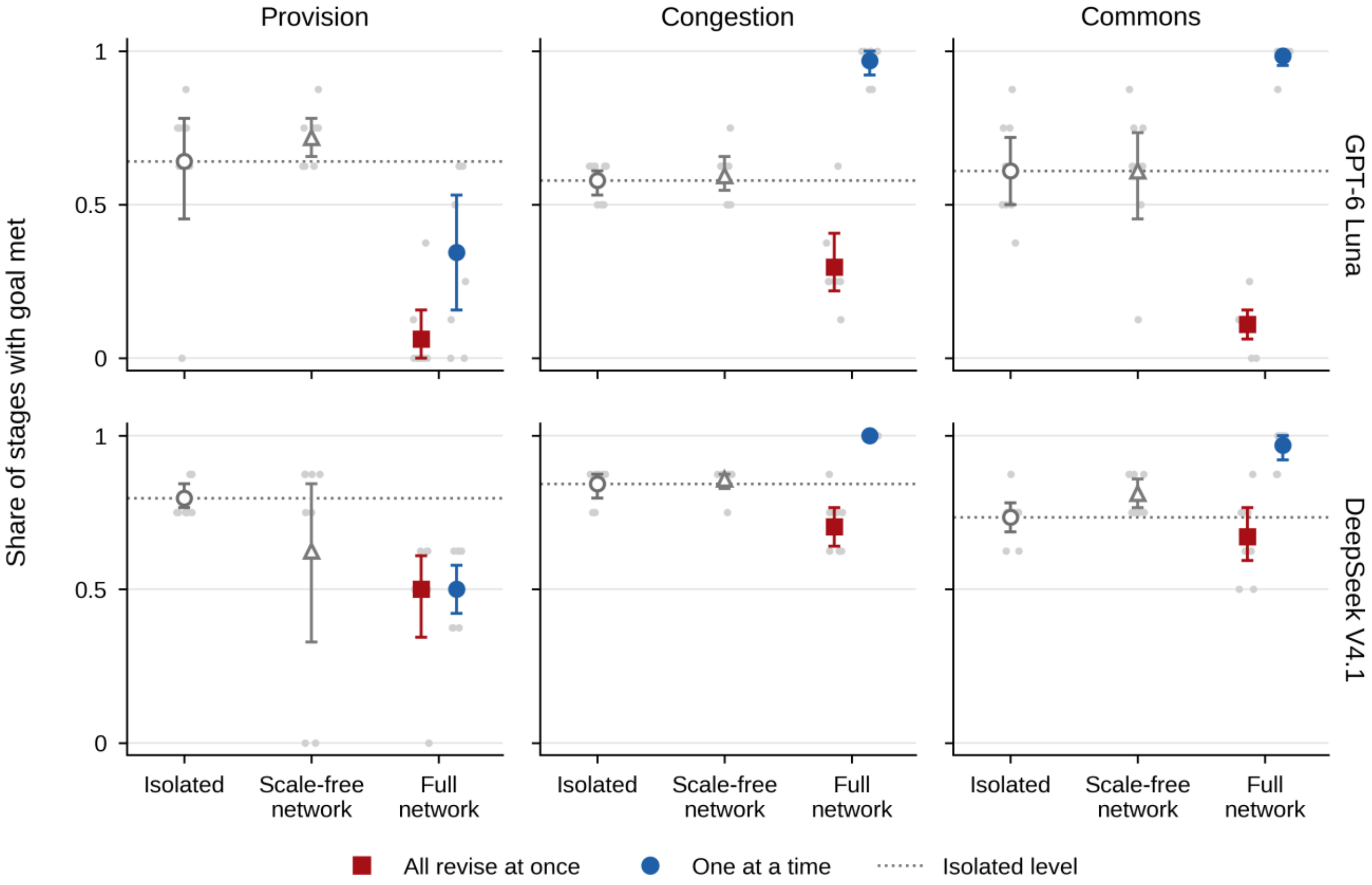

*Note.* The y axis is the share of the eight stages in which an organization of 14 AI agents met its goal. Columns are tasks and rows are models. The goal of each task is:

- provision: total contributions reach the stage’s need;
- congestion: total use stays within the safe limit;
- commons: total harvest stays within the safe harvest of a renewable stock.

Agents cannot message one another. In a stage, each agent submits an initial plan privately and may then revise it twice after seeing other agents’ current plans. Visibility depends on the structure:

- isolated agents see no one;
- in the scale-free network, agents see their neighbors (Holme–Kim graph, 2 links per node, triangle probability 0.3, eight realizations);
- in the full network, agents see everyone.

Isolated and scale-free organizations revise all at once. For the full network, squares show all 14 agents revising at the same time from the same information, and circles show agents revising one at a time in random order, each seeing the plans already revised. The dotted line marks the isolated level. Symbols are means over 8 organizations per cell, run on the same 8 simulated worlds. Whiskers are 95% bootstrap intervals (4,000 resamples of organizations). A cell whose organizations all score the same has a zero-width interval, as with DeepSeek congestion under one-at-a-time revision. Gray dots are individual organizations. GPT-6 Luna runs at low reasoning effort; DeepSeek V4.1 Flash runs with reasoning off. GPT-6 Luna’s scale-free cells come from a separate run with identical settings; in that run, the isolated cells and the all-at-once full-network cells were within 0.10 of those shown. DeepSeek shows no clear deficit in the commons (0.67 vs. 0.73). Model-based estimates with random effects for organization and world are reported in Table 3. For DeepSeek, 3.8% of responses did not follow the required output format and the agent kept its previous plan (zero on an initial plan); Table A1 shows that the provision deficit survives adjustment for this but the congestion deficit does not.

# Figure 3
# Goal Attainment and Correction Magnitude across Revision-Concurrency Conditions

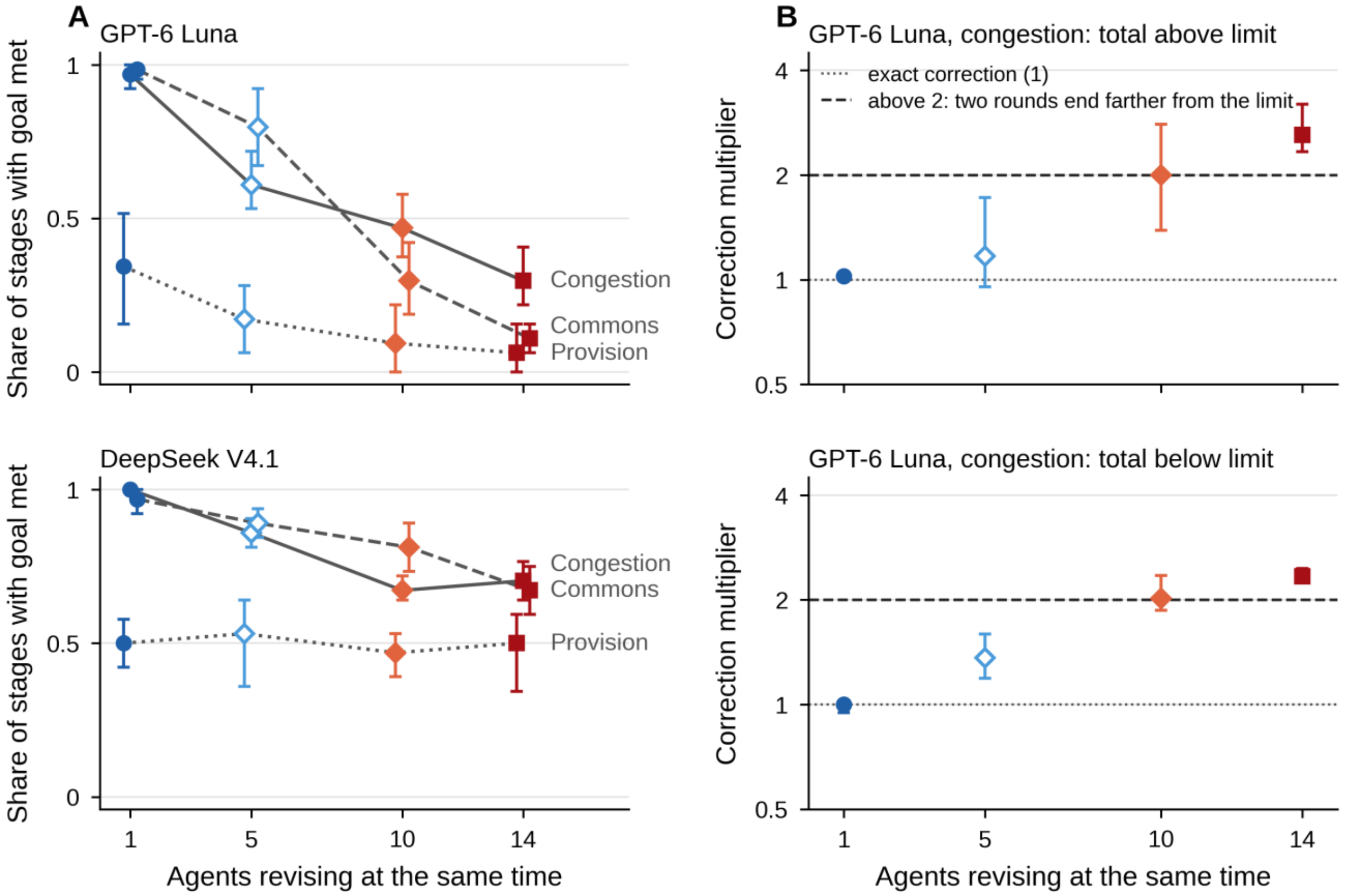

*Note.* (A) Share of the eight stages with the goal met, in the full network, by how many of the 14 agents revise at the same time. With 1, agents revise one at a time in random order, each seeing the plans already revised. With 5 or 10, a randomly chosen subset revises simultaneously from the plans as they stood at the start of the round while the others keep their plans; the subset is redrawn every round. With 14, all revise at once. Lines connect tasks (dotted, provision; solid, congestion; dashed, commons). Symbols are means over 8 organizations, slightly offset by task, and whiskers are 95% bootstrap intervals. (B) GPT-6 Luna, congestion. The correction multiplier is the change in the team total during a revision round divided by the gap between the team total and the safe limit at the start of that round: 1 is an exact correction and values above 1 overshoot. Rounds with a gap larger than 0.5 units, split by whether the total started above or below the limit. Symbols are medians across rounds, and whiskers are 95% bootstrap intervals from resampling organizations. The dotted line marks an exact correction (1), and the dashed line marks 2: with two revision rounds, a multiplier above 2 leaves the total farther from the limit after both rounds than before them. Rounds per point: 52–69 above the limit; below the limit, 4 for one at a time (shown for completeness) and 32–55 for the others. DeepSeek multipliers are in Table 5.

# Figure 4
## Individual Correction Shares across Revision-Concurrency Conditions

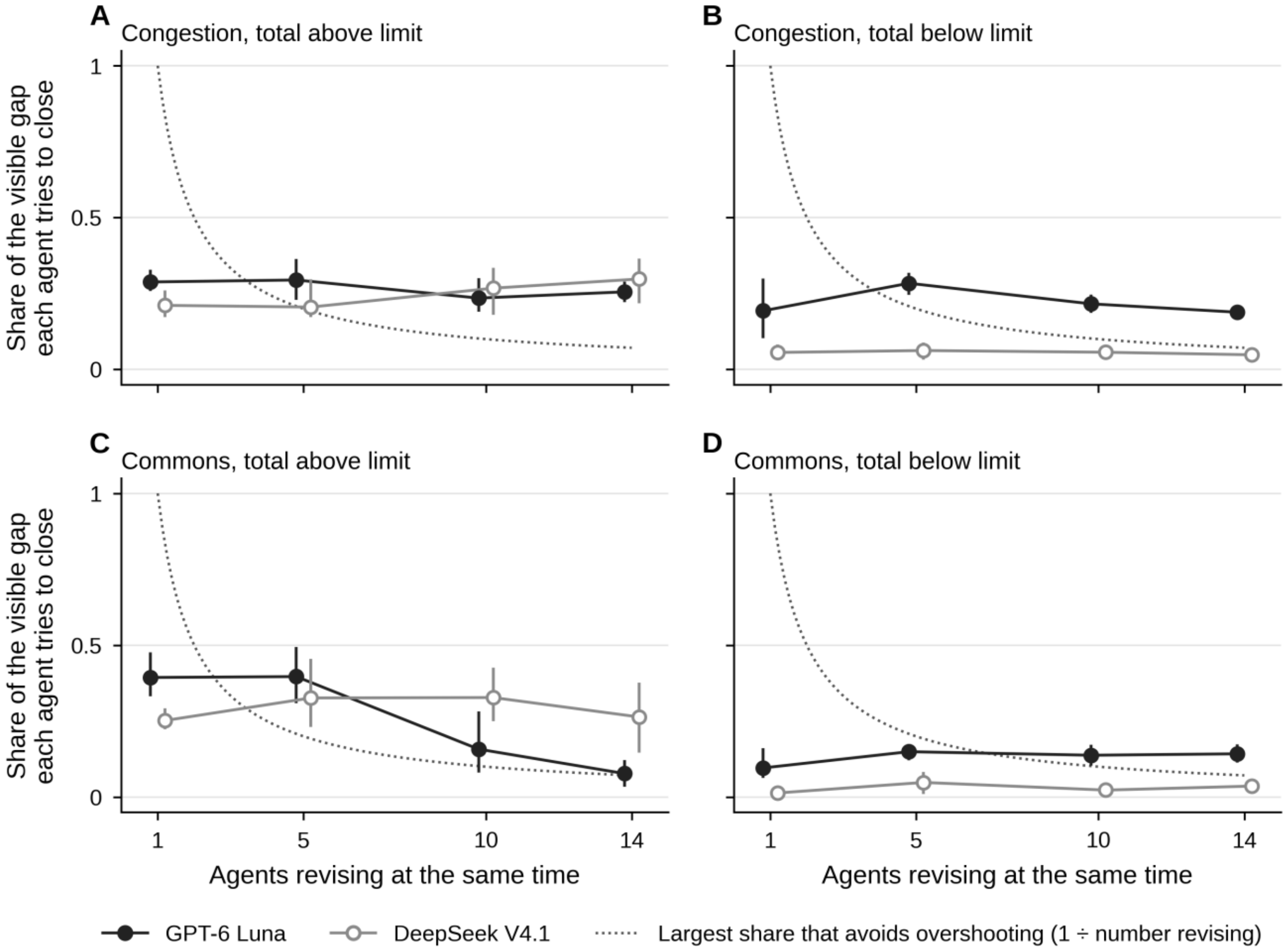

*Note.* Full network, agents see individual plans. For each revision, the gap is the distance between the safe limit and the team total the agent saw (its own current plan plus the 13 other agents’ current plans). The share is the agent’s change in its plan divided by that gap, so 0 means no change and 1 means the agent alone closed the whole gap. Symbols are means over agent revisions with a gap larger than 0.5 units (shares truncated at ±2), and whiskers are 95% bootstrap intervals from resampling organizations. The dotted curve is 1 divided by the number of agents revising at the same time: if every revising agent closes more than this share, the team overshoots. With one at a time, agents revise in sequence and each sees the plans already revised. In congestion, GPT-6 Luna agents close about a quarter of the visible gap whether 1, 5, 10, or 14 agents revise at once, about 3.6 times the non-overshooting share when all 14 revise together. Above the limit in the commons, GPT-6 Luna agents instead cut back less as more agents revise at once. DeepSeek points above the limit in congestion at 5 and 10 rest on 3 to 4 organizations, because few rounds started above the limit. Only decisions that followed the required output format are included (all GPT-6 Luna decisions; 96% of DeepSeek decisions, Table A1). Agent revisions per point: 41 to 1,337.

# Figure 5
## Simultaneous Revision Produces Overshooting in Congestion, Expansion Without Cutback in the Commons, and Stated Futility in Provision

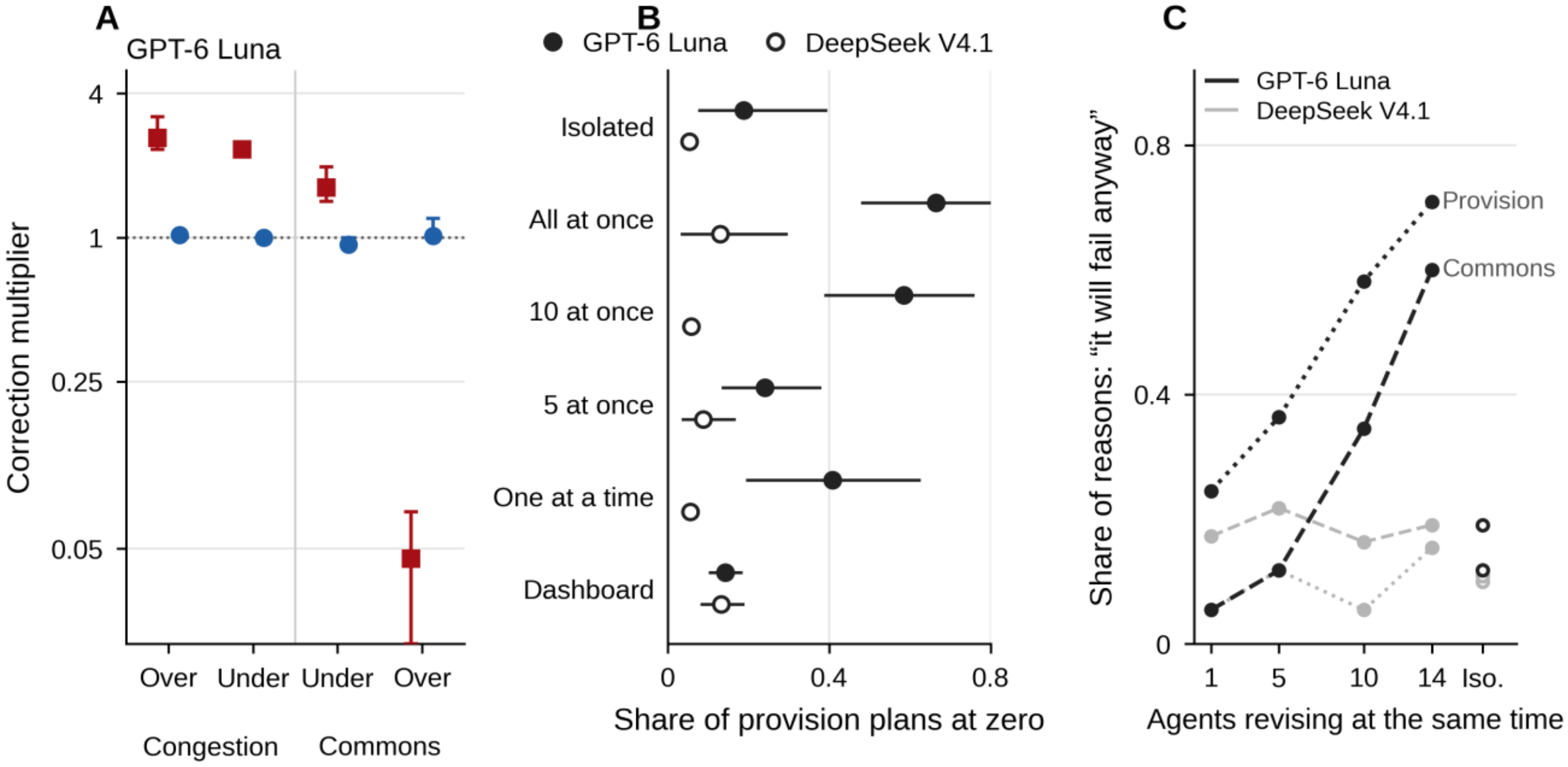

*Note.* (A) GPT-6 Luna, median correction multiplier (defined in Figure 3) when all agents revise at once (squares) and when they revise one at a time (circles). It is shown by task and by whether the team total started the round above (“Over”) or below (“Under”) the limit. Log scale; the dotted line marks an exact correction. The lower interval bound for the commons above the limit (0) is cut off at the axis floor. (B) Provision: share of executed plans equal to zero, meaning the agent withheld all of its capacity, for GPT-6 Luna (filled) and DeepSeek (open). The rows are the full network under each revision rule, isolated agents, and a full network in which agents see only the team total and the need (dashboard) and revise all at once. Symbols are means over 8 organizations with 95% bootstrap intervals. Withdrawal stays above the isolated level even when agents revise one at a time (0.41 vs 0.19). DeepSeek shows little withdrawal; its provision shortfall comes from smaller contributions (with all revising at once, the team total averages 0.88 of the need). (C) Share of agents’ stated reasons coded “it will fail anyway”: the agent states that the outcome is decided whatever it does. The x axis is the number of agents revising at the same time; Iso. means isolated agents. Black lines are GPT-6 Luna and gray lines are DeepSeek; dotted lines are provision and dashed lines are the commons. The codes come from a language model that saw only the task description and the reason text, applied to a stratified sample of 5,280 revision-round reasons, about 110 per point. A second coder agreed with it at Cohen’s $\kappa = 0.83$.

# Figure 6
## How Failure Unfolds: Overshooting in Congestion, Depletion in the Commons, and Withdrawal in Provision

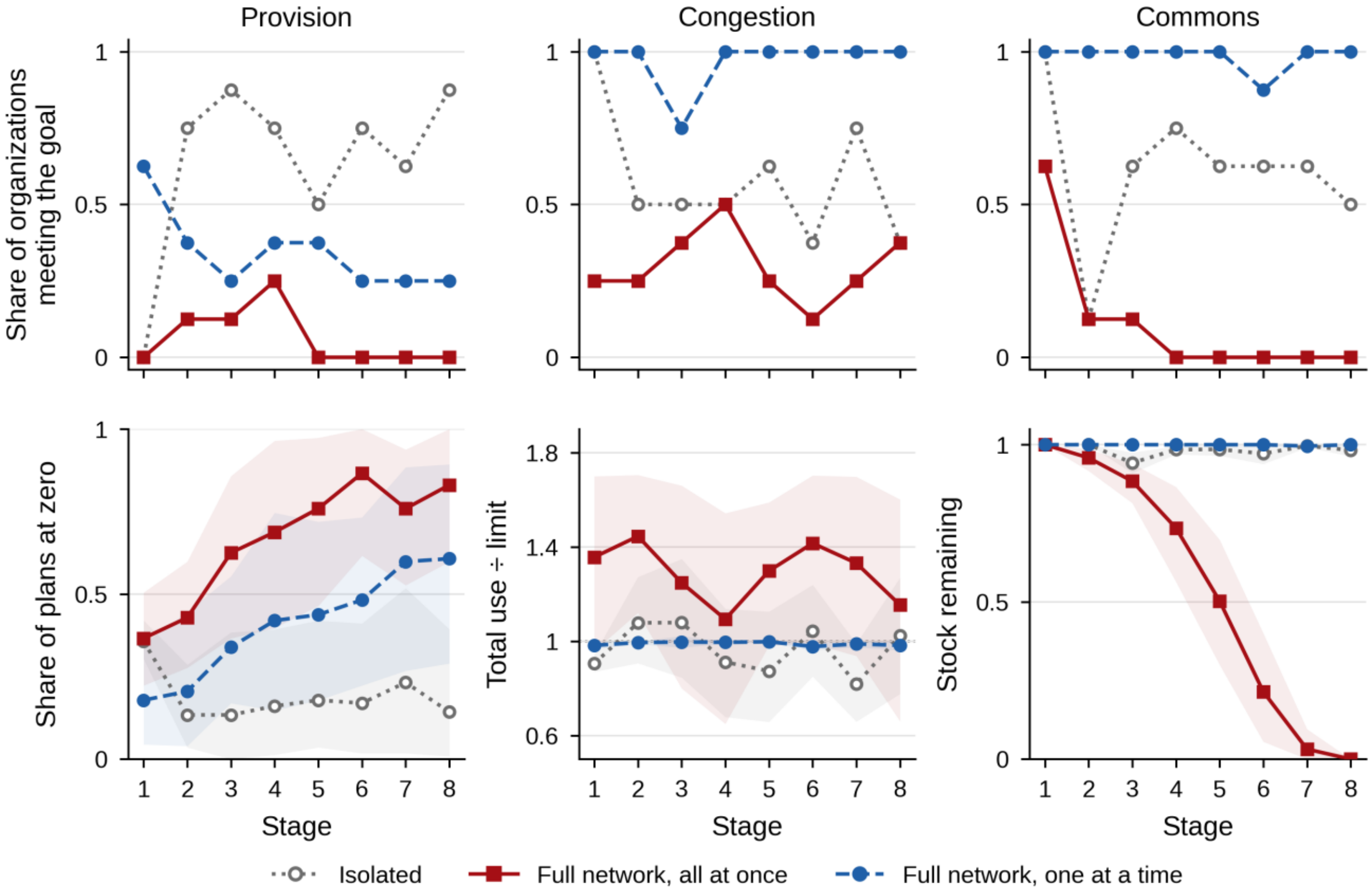

*Note.* GPT-6 Luna, 8 organizations per condition and task, same eight worlds in every condition. The top row shows the share of organizations meeting the goal at each stage. The bottom row shows the behavior behind it:

- provision: share of plans equal to zero;
- congestion: total use divided by the safe limit (1 = limit);
- commons: stock at the start of the stage as a share of its initial (maximum) level.

Bands in the bottom row are 95% bootstrap intervals. The top row has no bands because each point is the share of only 8 organizations at one stage, so its interval spans most of the range; intervals for goal attainment pooled over stages are in Figure 2. Stage values average over revision rounds; within stages, when all agents revised at once from above the congestion limit, the first revision round took the team total below the limit and the second round took it above the limit again in 92% of such stages. One-at-a-time revision keeps congestion and the commons at or near the goal from the first stage. In provision it slows withdrawal but does not stop it, and goal attainment stays below that of isolated agents. DeepSeek trajectories are in Figure A3 of the Online Appendix.

## Figure 7
## Tested Design Levers Have Task-Specific Effects

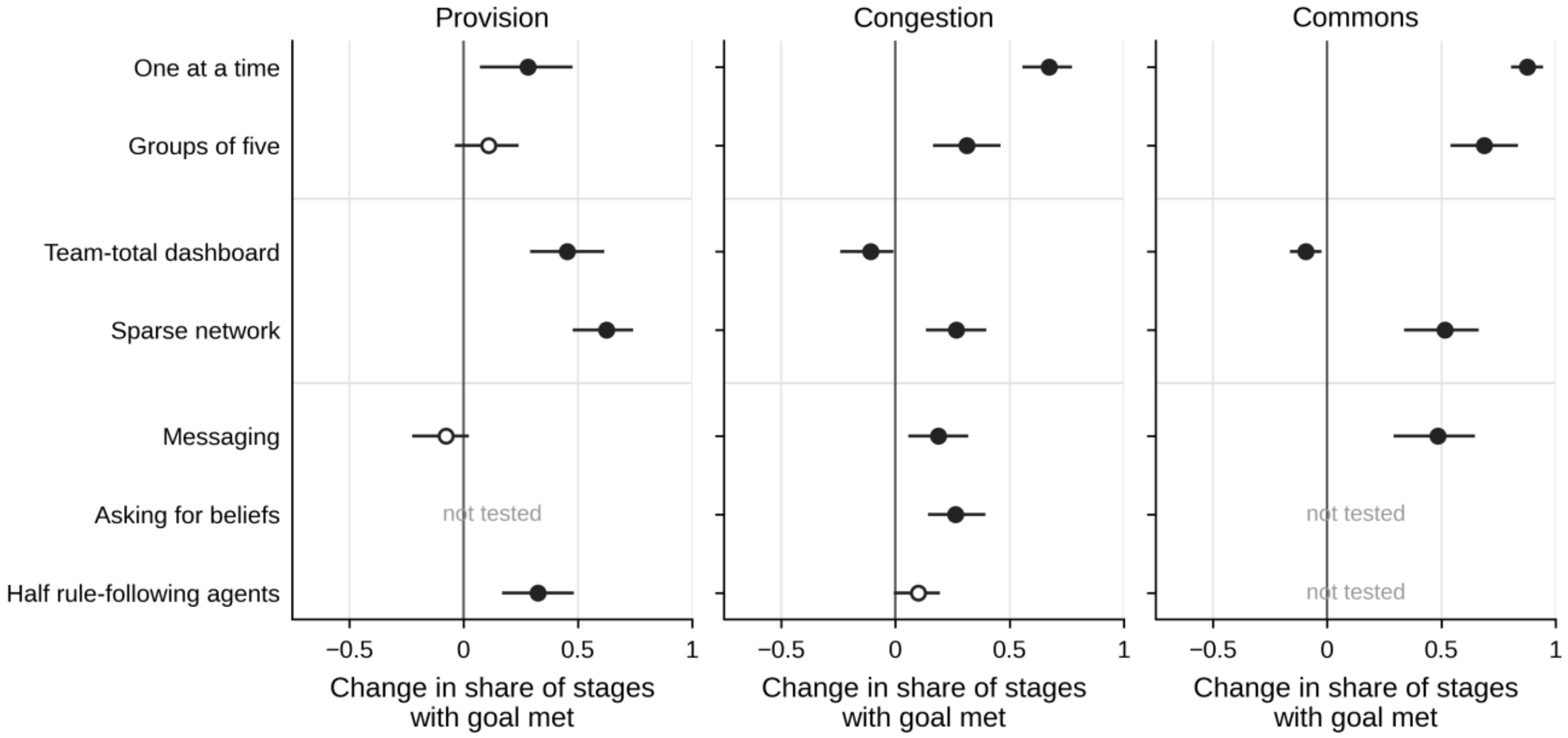

*Note.* GPT-6 Luna. Each point is the difference in the share of stages with the goal met between organizations with a design lever and organizations without it. Both were run with the same settings on the same simulated worlds, in a full network where all agents revise at once unless the lever changes that. The comparison groups are:

- timing and dashboard levers: the reference cells of Figure 2;
- sparse network and messaging: the full network in a separate replication;
- beliefs and rule-following agents: baselines in their own runs.

Baseline attainment therefore varies by row. Filled symbols mark 95% bootstrap intervals that exclude zero. The levers are:

- one at a time, and five agents at a time (five randomly chosen agents revise in each round while the others keep their plans): revision timing;
- team-total dashboard: agents see only the sum of plans and the need or safe limit;
- sparse network: scale-free network instead of the full network;
- messaging: agents may post a short message each round;
- asking for beliefs: with each plan, agents also state the total they expect from the others and the chance the stage succeeds (congestion only; the other task tested was at ceiling);
- half rule-following agents: 7 of 14 agents commit their capacity × (need ÷ total capacity) every round and ignore the others’ plans. Total capacity is hidden from the AI agents (tested in provision and congestion only).

Samples are 8 organizations per arm (10 for beliefs and rule-following agents).